\documentclass[
    aps,
    pra,
    superscriptaddress,
    graphicx,
    amsmath,
    amssymb,
    reprint,
    floatfix,
    ]{revtex4-1}
\usepackage{macros,orcidlink}
\usepackage{graphicx} 
\usepackage{caption}
\usepackage{physics}
\usepackage{amsmath}
\usepackage{amsfonts}
\usepackage{braket}
\usepackage{color}
\usepackage{xcolor}
\usepackage{qcircuit}
\usepackage{xcolor}
\usepackage[normalem]{ulem}
\usepackage{verbatim}

\def \addQNMI {Quantum New Mexico Institute, University of New Mexico, Albuquerque, 87131, NM, USA}

\def \addLANL {Los Alamos National Laboratory, Los Alamos, NM, USA}
\def \addPandAUNM {Department of Physics and Astronomy, University of New Mexico, Albuquerque, NM, 87106, USA}

\makeatletter
\def\doauthor#1#2#3{%
  \ignorespaces#1\unskip\@listcomma
  \begingroup
   #3%
  \@if@empty{#2}{\endgroup{}{}}{\endgroup{\comma@space}{}%
   \begingroup
    \def\@join##1##2##3{%
      \@if@empty{##2}{}{##2\textsuperscript{,\,}}\frontmatter@footnote{##3}}%
    #2%
   \endgroup}%
  \space \@listand
}
\makeatother

\begin{document}

\setlength{\abovecaptionskip}{5pt plus 2pt minus 2pt}
\setlength{\textfloatsep}{5pt plus 2pt minus 2pt}

\title{Fast all-optical universal control of nuclear spin qudits in $^{87}$Sr atoms} 

\author{Omar Ibna Nazim}\email{onazim@unm.edu}
\thanks{These authors contributed equally to this work.}
\affiliation{\addQNMI} \affiliation{\addPandAUNM}

\author{Vikas Buchemmavari \orcidlink{0000-0002-1592-5626}}
\thanks{These authors contributed equally to this work.}
\altaffiliation{Present address: Atom Computing, Berkeley, CA}
\affiliation{\addQNMI} 
\affiliation{\addPandAUNM}

\author{Enrique A. Segura Carrillo}
\affiliation{\addJILA} \affiliation{\addLANL} 

\author{Eric J. Meier}
\affiliation{\addLANL} 

\author{Michael J. Martin}
\affiliation{\addQNMI} \affiliation{\addLANL} 

\author{Ivan H. Deutsch}
\affiliation{\addQNMI} \affiliation{\addPandAUNM}

\begin{abstract}
We study a protocol for universal, fast, quantum control of the 10-dimensional qudit encoded in the magnetic sublevels of the $I=9/2$ nuclear spin of neutral $^{87}$Sr atoms in the electronic ground state. Previously proposed control tools include strong magnetic rf-fields which can be difficult to rapidly modulate and enable only submanifold control. In this work, we devise methods based on the spin-dependent AC Stark shift to implement fast all-optical control on the full Hilbert space. Employing a sequence of circularly polarized laser pulses propagating in different directions and tuned near the $(5s^2)\; ^1S_0 \rightarrow (5s5p)\; ^3P_1$ intercombination line, one can produce vector and tensor light shifts which are sufficient for universal control. We use quantum optimal control techniques to design pulses that can implement any unitary map in the group SU(10). We numerically simulate the quantum speed limit for universal control and derive an analytic estimate based on the Wehrl entropy and the Majorana stellar representation. We also use a full master equation model to simulate the fidelities of the desired maps, including the effects of optical pumping due to photon scattering.  We find that fidelities $>99.9$\% and $>99$\% on a time scale of order $10$ $\mu$s and $100$ $\mu$s are achievable for arbitrary state preparation and unitary maps, respectively, with current technology.  In principle, nearly arbitrarily high fidelities are achievable in the far off resonance limit, albeit with a tradeoff in speed.
\end{abstract}

\maketitle

\section{Introduction}

As quantum information processors mature, new architectures are emerging that can harness hardware aware features for quantum advantage.  Of particular interest in many applications is encoding information in qudits, d-level systems with $d>2$~\cite{wang_hu_sanders_kais_qudits_2020_review}.  Qudits are natural entities in simulation of field theories~\cite{PRD_Savage_ciavarella_klco_qudit_high_energy_2021}, enable architectures for multiple qubits in a single atom~\cite{Allcock_2021_OMG_Wineland_AppliedPL,Covey_jia_2024_Ququart_npjQuantum_Yb,yang_Duan_2022_NaturePhysics_dual_type}, error correction with a logical qubit encoded in a large qudit~\cite{Gross_PRL_2021_spin_code_QEC,omanakuttan2024faulttolerant,debry_Chiaverini_Qudit_ion,Lim_Vaganov_Ardavan_PRL_2025_spin_QEC_experiment,Li_2025_sympathetic_autonomous_Du}, and base-$d$ quantum computation~\cite{wang_hu_sanders_kais_qudits_2020_review}.  Qudits also hold promise in quantum metrology~\cite{toth2014quantum} and communications~\cite{erhard2020advances}.

Encoding a $d$-dimensional qudit in a physical subsystem requires $d$ long lived states, which has been achieved in superconducting systems (e.g. oscillators~\cite{Roy_Fatemi_spincat_PRX_2025} and heavy transmons~\cite{Goss_Siddiqui_transmon_qutrit_entangling_2022,Champion_blok_PRX_transmon_spin_2025}) and atomic systems (e.g. trapped ions~\cite{Hrmo_Ringbauer_blatt_ion_qudit_Naturecomm_2023,low_senko_ion_qudit_2023_npj_control}, neutral atoms~\cite{Anderson_16_level_qudit_Jessen_PRL_2015,Omanakuttan_Deutsch_10_level_Sr_PRAletters_2021,Lindon_LeBlanc_qutrit_PRApp_2023} and solid-state defects~\cite{Yu_Morello_spin_cat_NaturePhysics_2025}). 
The large nuclear spin $I$ of fermionic alkaline earth atoms provides a naturally robust $d=2I+1$ dimensional qudit with exceptionally long coherence times~\cite{Reichenbach_QND_cooling,Daley_AE_PRL_2008,gorshkov_AE_PRL_2009}.
Because the total electron angular momentum is $J=0$ in the ground $^1S_0$ state, the nuclear spin is well isolated from the environment. As a physical spin system, it forms a well defined subspace governed by well understood symmetries, offering a platform for qudit information processing.

While the atomic nuclear spin is strongly isolated from the external environment by the closed electronic shells and weak magnetic dipole moment, these features also make it more difficult to manipulate.  In previous work we showed that universal qudit control is possible through light shifts and Larmor precession with modulated rf-magnetic fields~\cite{Omanakuttan_Deutsch_10_level_Sr_PRAletters_2021}. Such control, however, is slow and is challenging to implement given the bandwidth requirements on magnetic field waveforms.  In this work we study an {\em all optical approach} to control a $d=10$ qudit encoded in the $I=9/2$ nuclear spin of $^{87}$Sr atoms in the electronic ground state.  Laser-based approaches have been proposed and experimentally demonstrated, but have thus far achieved only partial control over the nuclear spin manifold based on resolved Givens rotations~\cite{Ahmed_Sr_paris_qudit_2025, Krondorfer_PRA_2025_ONER}. Another universal all-optical control scheme has been proposed through state-selective addressing of Raman transitions via hyperfine mixing in the presence of a strong magnetic field, but this will limit the overall speed of gates ~\cite{krondorfer2026all}. Our approach is based on quantum optimal control and can achieve fast universal SU(10) gates on nuclear spins with experimentally practical parameters.

We first address the fundamental question of universal controllability, taking into account the available optical interactions, the number of independent control parameters, and the structure of the control sequences in Sec. II.  We investigate the quantum speed limits associated with these schemes and derive estimates of time required for state preparation.  In Sec. III we support these analytical results with numerical simulations demonstrating the preparation of arbitrary single-qudit states and the implementation of arbitrary single-qudit gates. Finally, we simulate the expected fidelities for arbitrary state preparation and general SU(10) maps using a master equation, including the effects of photon scattering and its associated optical pumping.  Together, our results establish the feasibility and the fundamental limits of fast, universal all-optical nuclear-spin control in $^{87}$Sr.

\begin{figure}[htp]
    \centering
    \includegraphics[width =1\columnwidth]{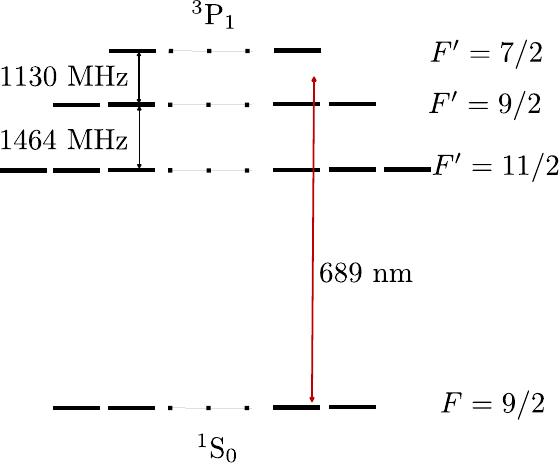}
    \caption{ Level structure of $^{87}$Sr. The ground state, $^1S_0$,  with $F=I=9/2$ is coupled to the $^3P_1$ excited state, which consists of three hyperfine manifolds $F'=7/2,9/2,11/2$.  } \label{fig:level_structure}
\end{figure}
\section{Control Protocol}
\subsection{Control Hamiltonian}\label{sec:Level_structure}
We seek to optically control the nuclear spin in the electronic ground state $(5s^2)\;^1S_0$.  The light only directly couples to the electrons and indirectly to the nuclear spin through the hyperfine interaction. We will achieve this through off-resonant excitation to an excited state with large hyperfine interaction but a long lifetime to avoid decoherence by spontaneous emission.   For this purpose we consider the intercombination line, $(5s^2)\;^1S_0 \rightarrow (5s5p)\;^3P_1$, with level diagram shown in Fig.~\ref{fig:level_structure}.  For a given polarized monochromatic laser field $\mathbf{E}_L =\mathrm{Re}(\vec{\epsilon}E_0 e^{-i\omega_Lt})$, adiabatic elimination of the excited state leads to a light-shift interaction on the ground state.  Expressed in an irreducible representation of scalar, vector, and tensor light shifts, the Hamiltonian is given by~\cite{longpaper},
\begin{equation}
\begin{aligned}
    H_{\mathrm{LS}} = \sum_{F'} \frac{\Omega^2}{4}\frac{\Delta_{F'}}{\Delta_{F'}^2+\Gamma^2/4}\bigg( C_{F'F}^{(0)}+iC_{F'F}^{(1)}~({\vec{\epsilon}}^*\times\vec{\epsilon})\cdot {\mathbf{F}}  \\
    +C_{F'F}^{(2)} ~\big( |\vec{\epsilon}\cdot{\mathbf{F}}|^2-{\mathbf{F}}^2/3 \big)  \bigg),
\end{aligned}
\label{eq:lightshifthamiltonian}
\end{equation}
where $\mathbf{F}$ is the atomic total angular (here and throughout $\hbar=1$).  Here $F=I=9/2$, pure nuclear spin, with $J=0$.  $\Omega$ is the Rabi frequency defined by the reduced dipole matrix element of the $^1S_0 \rightarrow \; ^3P_1$ transition, $\Delta_{F'}$ is the detuning from the excited manifold $F'$, and $\Gamma$ is the spontaneous emission rate.  $C_{F'F}^{(0)},\; C_{F'F}^{(1)}\; ,C_{F'F}^{(2)}$ are the scalar, vector and tensor coefficients for that particular hyperfine resonance, as given in Appendix A of~\cite{longpaper}.  The combination of vector and tensor light shifts is sufficient for universal control.

\begin{figure}[!htp]
    \centering
    \includegraphics[width=1\columnwidth]{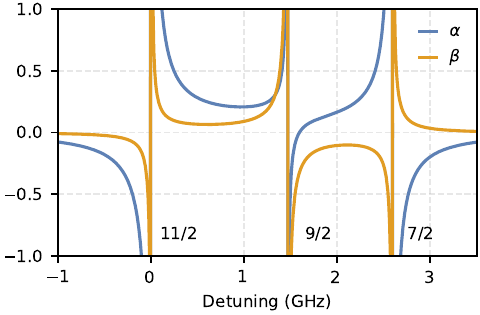}
    \caption{Vector/tensor light shift coefficients $\alpha,\beta$ ( Eq. (\ref{eqn:coefficients})) as a function of detuning relative to the $F'=11/2$ resonance. The $F'=7/2,9/2,11/2$ resonances correspond to the points where the curves diverge, from right to left respectively. Near the halfway point between $F'=9/2$ and 11/2, $\alpha$ and $\beta$ have relatively large values with weak dependence on the laser detuning. }
    \label{fig:coefficients}
\end{figure}

To simplify the expressions, we group the contributions from the three excited manifolds together as
\begin{align}\begin{split}
\label{eqn:coefficients}
    \alpha = \sum_{F'} \frac{\Delta_c\Delta_{F'}}    {\Delta_{F'}^2+\Gamma^2/4} C_{F'F}^{(1)} \\ 
    \beta = \sum_{F'} \frac{\Delta_c\Delta_{F'}}    {\Delta_{F'}^2+\Gamma^2/4} C_{F'F}^{(2)}.
\end{split}
\end{align}
Here, $\Delta_c/2\pi =1$ GHz is a characteristic scaling constant with the magnitude of the order of the splitting of the $^3P_1$ manifold.
Using these unitless coefficients, for a given laser frequency, the effective Hamiltonian becomes
\begin{equation}
    H_{LS} = \frac{\Omega^2}{4\Delta_c}\bigg( i\alpha(\vec{\epsilon}^*\times\vec{\epsilon})\cdot\vec{\mathbf{F}} + \beta |\vec{\epsilon}\cdot\vec{\mathbf{F}}|^2 \bigg),
\end{equation}
where we have neglected the terms proportional to the identity operator on the spin.  The behavior of the vector and tensor coefficients as a function of laser detuning is critical to the control protocol, as shown in Fig.~\ref{fig:coefficients}. 

We seek both large vector and tensor terms and small decoherence effects from photon scattering.  One potential operating point is detuning near midway between the $^3P_1$ hyperfine manifolds.  With this choice, these coefficients are large and have slow variation with detuning, making the protocol more robust to imperfections.  An alternative operating point is to choose a detuning that is large compared to the $^3P_1$ hyperfine splitting.  We will find that while the vector and tensor light shifts fall off rapidly, the rate of optical pumping falls off even faster, making this potentially attractive when a large intensity field is available.  We will analyze this further in Sec. III.

In addition to detuning, we can design the vector and tensor contributions to the light shift through the choice of laser polarization. Consider a laser with wave vector $\mathbf{k}$ and a polarization vector $\vec{\epsilon}$ satisfying $\mathbf{k}\cdot\vec{\epsilon}=0$. 
For the linear polarization, $\vec{\epsilon}=\vec{\epsilon}^*$, which eliminates the vector light shift.  Thus, only the quadratic contribution remains, and ignoring the scalar light shift which is proportional to the identity, we get
\begin{equation}
    H_{LS} = \frac{\Omega^2}{4\Delta_c}\beta F_\epsilon^2,
\end{equation}
where $F_\epsilon=\vec{\epsilon}\cdot\mathbf{F}$ is the spin vector in the direction of the linear polarization. 

For a right handed circular polarization with propagation vector in the direction $\vec{e}_{k}$ and polarization vector $\vec{\epsilon}=\frac{\vec{e}_1+i\vec{e}_2}{\sqrt{2}}$, $i(\vec{\epsilon}^* \times\vec{\epsilon})\cdot\mathbf{F} = -F_k$.  The tensor quadratic contribution evaluates to
\begin{equation}
\begin{split}
    |\vec{\epsilon}\cdot{\mathbf{F}}|^2 &= \frac{1}{2}\big[ (\vec{\epsilon}\cdot\mathbf{F})^\dagger(\vec{\epsilon}\cdot\mathbf{F}) + (\vec{\epsilon}\cdot\mathbf{F})(\vec{\epsilon}\cdot\mathbf{F})^\dagger \big]\\
    &= \frac{1}{2}\big[F_1^2+F_2^2\big] = \frac{1}{2}\big[\mathbf{F}^2-F_k^2\big]
\end{split}
\end{equation}
As $\mathbf{F}^2$ is proportional to the identity operator, the total light shift Hamiltonian is
\begin{equation}
    H_k=-\frac{\Omega^2}{4\Delta_c}\left( \alpha F_k+\frac{\beta}{2}F_k^2\right) \label{eqn.circular_Hamiltonian}
\end{equation}
Circular polarization thus generates both linear and quadratic spin operators along the propagation vector, which will be sufficient for universal control~\cite{Merkel_PRA_control,Chaudhury_Jessen_Qudit_7_level_PRL_2007}.

\subsection{Controllability}\label{sec:alternating_control}

\begin{figure}[!htp]
    \centering
    \includegraphics[trim=3.9cm 1.7cm 0cm 0cm, clip,width =1\columnwidth]{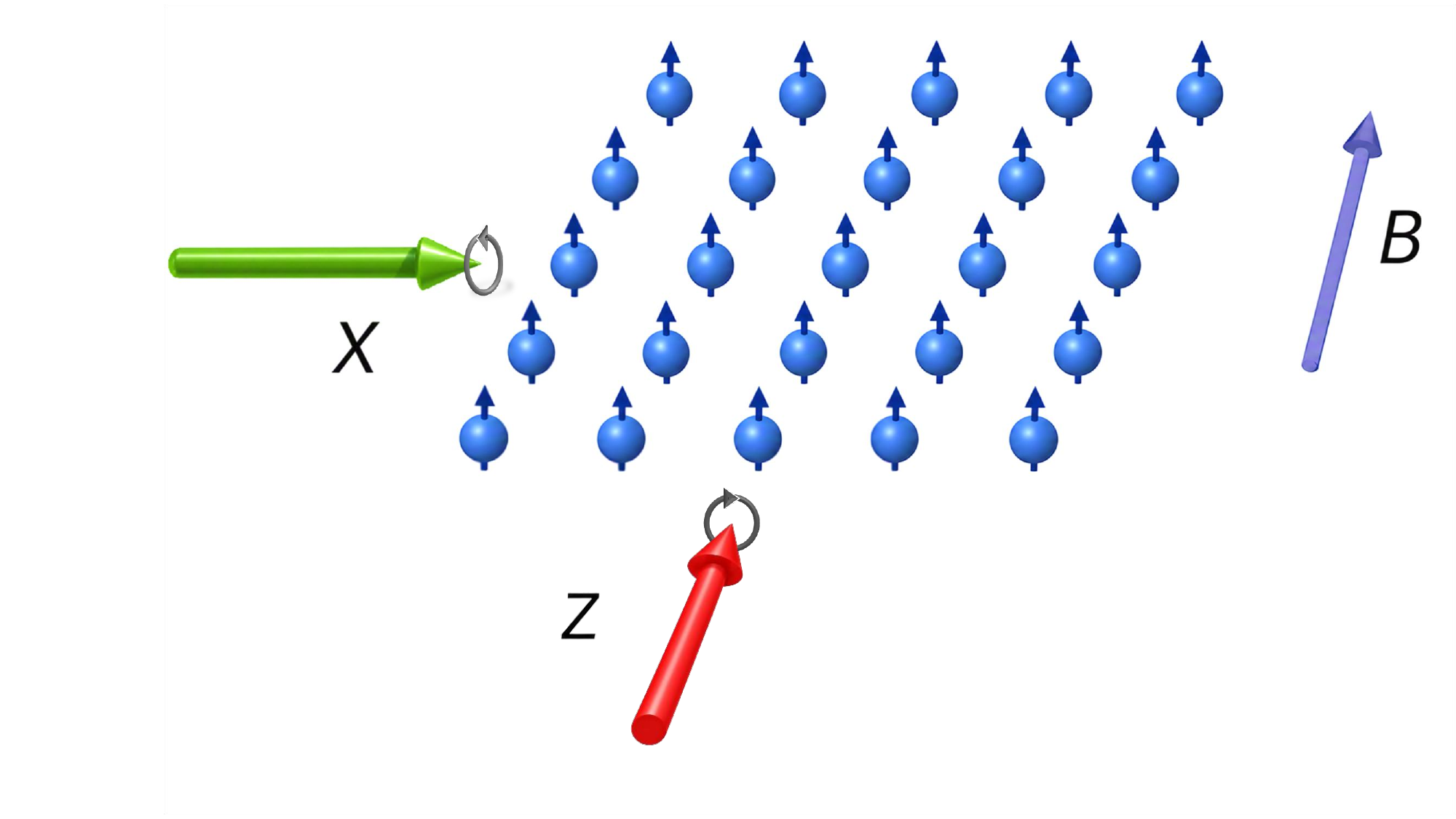}
    \caption{Schematic of the control protocol. Alternating circularly polarized pulses incident on the array of atoms, propagating in the $x$ and $z$ directions respectively, induce the tensor and vector light shifts to implement the desired SU(10) control. }
    \label{fig:laser_beams}
\end{figure}

Given a time-dependent Hamiltonian acting on a qudit of the form $H_c(t) = \sum_i \lambda_i(t) H_i$, the system is controllable if $\{H_i\}$ generates the Lie algebra su$(d)$~\cite{merkel2009}.  For a spin system, a sufficient condition is that the set includes the generators of SU(2), plus one Hamiltonian that is quadratic in a spin component~\cite{merkel2009}.  We consider here the generating set $\{H_x,H_z\}$, as given in Eq. (\ref{eqn.circular_Hamiltonian}), corresponding to the light shift induced by two circularly polarized waves propagating in the $x$ and $z$ directions as shown in Fig.~\ref{fig:laser_beams}. Here the Hamiltonians are generators of the Lie group U$(2I+1)$ for any spin $I$. We achieve SU$(10)$ controllability as a byproduct of U$(10)$ controllability, since the generating set is not traceless. This configuration was considered in~\cite{Jenkins_Kaufman_Yb_PRX_2022,muniz_prxq_Atom_gates} for the control of the $I=1/2$ nuclear spin of $^{171}$Yb. 

We consider a simple control waveform consisting of alternating pulses of circularly polarized laser beams incident along the $x$ and $z$ directions. We apply a total of $K$ pulses with the control parameters being the durations of these pulses. 
The unitaries corresponding to the $j^{th}$ pulse is
\begin{equation}
    \begin{aligned}
        U_j &= e^{i(\alpha F_x+\frac{\beta}{2} F_x^2)t_j} &\mathrm{~~~for ~odd ~}j\\
        U_j &= e^{i(\alpha F_z+\frac{\beta}{2} F_z^2)t_j} &\mathrm{~~~for ~even ~}j
    \end{aligned}
\end{equation}
 $t_j$ is the dimensionless time in units of $\big(\frac{\Omega^2}{4\Delta_c}\big)^{-1}$, characteristic of the light shift.  We parameterize the full unitary operator implemented by $\vec t=\{t_1,t_2,\ldots,t_K\}$ as follows:
\begin{equation}
    U_{\vec{t}} = U_KU_{K-1}\ldots U_3U_2U_1 \label{eqn:ControlUnitary}
\end{equation}
By implementing sufficiently many laser pulses for appropriately chosen durations, arbitrary SU(10) unitary operations can be realized.

Although the control Hamiltonian is sufficient to generate the U$(2I+1)$ Lie group, the ability to implement arbitrary unitary operations relies on the control protocol. Firstly, at least $d^2$ parameters are needed for U$(d)$ controllability. Since each pulse $U_j$ has a single free parameter $t_j$, Eq. (\ref{eqn:ControlUnitary}), $K=d^2$ steps are required for the control unitary to be able to prepare any target unitary operator. The question, thus, is whether these $d^2$ parameters are redundant, or whether each of them allows a unique degree of control. To be precise, the operators $\partial U_{\vec{t}}/\partial t_i$ lie in the tangent space of U$(d)$ at the point $U_{\vec{t}}$, and they must be linearly independent to span the $d^2$ dimensional u$(d)$ Lie algebra. Mathematically, the matrix
\begin{align}\LARGE
    \begin{bmatrix}
        \frac{\partial U_{\vec{t}}}{\partial t_1}&\frac{\partial U_{\vec{t}}}{\partial t_2}&\cdots&\frac{\partial U_{\vec{t}}}{\partial t_{d^2}}
    \end{bmatrix}
    \label{locmatrix}
\end{align}
must have rank $d^2$. We evaluate these operators numerically using the spherical tensors as an operator basis and calculate the rank or number of linearly independent operators by constructing partial Jacobian matrices (see Appendix A). For randomly chosen unitaries, the rank increases linearly with time steps up to $d^2$. This trend demonstrates local operator controllability at random points in the U$(d)$ manifold \cite{gago2023determining}. 

While this system is controllable on the full unitary group, the global phase is not experimentally observable. When implementing quantum optimal control, we will restrict our analysis to the special unitary group. For SU($d$) controllability, the operators $\partial U_{\vec{t}}/\partial t_i$ must span the su($d$) Lie algebra.

\subsection{Analytical Speed Limit}
The Hamiltonian determines the Lie algebraic controllability in quantum optimal control, but a minimum time is needed to reach an arbitrary state in Hilbert space with the available field strengths and bandwidth.  This is known as the quantum speed limit (QSL)~\cite{deffner2017quantum}.  The states that are the most ``complex" will require the most resources and the longest time to reach, on average.   We can quantify this complexity using the Majorana stellar representation~\cite{majorana1932atomi} and the related Wehrl entropy~\cite{wehrl1978general}.

In the Majorana stellar representation, a spin  $J$ state is represented in the symmetric subspace of $N=2J$ spin 1/2 particles. A state in this Hilbert space  is thus specified by $2J$ Bloch vectors on the sphere,
\begin{equation}
\ket{\psi}=\left\{ \ket{\uparrow}_{\mathbf{n}_1}\otimes \ket{\uparrow}_{\mathbf{n}_2}\otimes \cdots \ket{\uparrow}_{\mathbf{n}_{2J}}\right\}_{sym}.
\end{equation}
The vectors $\left\{\mathbf{n}_1, \mathbf{n}_2, \cdots \mathbf{n}_{2J}\right\}$ are known as the Majorana stars, and are antipolar to the zeros of the Husimi $Q$ function,
\begin{align}
Q(\bold{n})=\frac{2J+1}{4\pi}\langle J,\bold{n}|\rho|J,\bold{n}\rangle,
\end{align}
where $\ket{J,\mathbf{n}}=\ket{\uparrow}_{\mathbf{n}}^{\otimes 2J}$ is a spin-coherent state (SCS).  An SCS represents the simplest state -- all Majorana stars align along the same directions.  More complex states correspond to a spread of the stars across the sphere. Thus, in this representation, the task of state preparation boils down to altering the relative distance of the stars and rotating the whole constellation, preserving the relative distances. A quadratic Hamiltonian term can change the relative distances of the stars, whereas a linear Hamiltonian can only rotate the constellation as a whole. This elucidates the different roles of the linear and quadratic terms of the Hamiltonian in state preparation.

To quantify the complexity of the state, we use the Wehrl entropy, a complexity measure which relates to the relative distances of the Majorana stars~\cite{goldberg2020extremal}.  The Wehrl entropy is defined as the Shannon entropy of the Husimi distribution,
\begin{align}
    S_W(\rho)=-\int d\bold{n} Q(\bold{n}) \ln Q(\bold{n})=-\mathrm{Tr}(\rho \;\widehat{\ln Q}),
\end{align}
where $\widehat{\ln Q}$ is the operator whose $P$-representation is 
\begin{align}
\widehat{\ln Q}=\frac{2J+1}{4\pi}\int  d\bold{n} \;\ln Q(\bold{n})\ket{\bold{n}}\bra{\bold{n}}. 
\end{align}
The Wehrl entropy assumes its minimum value for spin coherent states \cite{lieb2014proof} when all the stars are aligned along the same direction, and obtains its maximum value for maximally unpolarized ``anticoherent" states~\cite{baecklund2013four}. Linear Hamiltonians, which generate SU(2) rotations, rigidly rotate the stars and do not change the Wehrl entropy. For our control protocol, only the quadratic Hamiltonian can alter the relative distance between the stars. The rate of Wehrl entropy change with time is then
\begin{align}
    \dot{S}_W(\rho)=-Tr[\dot{\rho} \widehat{\ln Q}]=\frac{i}{\hbar}Tr[[H,\rho] \widehat{\ln Q}]=\frac{i}{\hbar}Tr[[\rho,\widehat{\ln Q}] H].
\end{align}
Here, $  Tr[\rho \dot{\widehat{\ln Q}}]=0$ due to normalization.

To estimate the speed limit, we consider the time required to prepare the maximally unpolarized state from a spin coherent state at the average rate of  Wehrl entropy generation. If the mean Wehrl entropy generation rate over all the control steps is $|\dot{S}^{ave}_W|$, the speed limit estimate can be obtained according to  
\begin{align}
    S_W^{max}-S_W^{min}=\int_0^T \dot{S}_W dt \approx |\dot{S}_W^{ave}| T \\ \implies T\approx \frac{  S_W^{max}-S_W^{min}}{|\dot{S}_W^{ave}|}. \label{eqn:QSLestimate}
\end{align}

For $J=9/2$ (here the nuclear spin), numerically optimizing over all pure states, we find
\begin{align}
    S_W^{min}=0.9,\quad
    S_W^{max}=2.194.
\end{align}
We obtain $|\dot{S}_W^{\mathrm{ave}}|$ numerically by generating a random state with maximal Wehrl entropy using our optimal control protocol. The maximal Wehrl entropy states are found by optimizing over the pure state space. Starting from the initial spin-coherent state, we sequentially apply the optimized control waveforms to obtain a set of intermediate states that trace the evolution from the initial state to the final state. We then calculate the Wehrl entropy generation rate for each intermediate state and take the average to obtain the mean Wehrl entropy generation rate over the trajectory. Averaging over multiple maximal Wehrl entropy state preparation trajectories, we obtain an estimate of the average Wehrl entropy generation rate and the speed limit. However, this estimate of the speed limit only accounts for the coefficient of quadratic terms $\beta$,  since linear terms or SU(2) generators only rotate the entire constellation, without increasing Wehrl entropy.

\section{Results}

\subsection{Quantum optimal control using GRAPE}
We use the GRAPE (GRadient Ascent for Pulse Engineering) algorithm~\cite{Khaneja_Glaser_2005_GRAPE} to find control parameters defined by the pulse durations $\{t_1,t_2,\ldots t_{K}\}$ which implement the target $\mathrm{SU}(10)$ operation. Consider the task of starting with an initial fiducial state $\ket{\psi_0}$ and preparing a target state $\ket{\psi}$ at the end of the pulse sequence. We define the cost function, which is simply the negative fidelity of this transformation,
\begin{equation}
    \mathcal{C}=-|\bra{\psi}U_{\vec t}\ket{\psi_0}|^2.
\end{equation}
We use a numerical optimizer to minimize this cost function (thereby maximizing the fidelity), and determine the corresponding optimal vector $\vec{t}$. This problem typically has a well behaved control landscape and does not have barren plateau behavior or suboptimal traps~\cite{brif2010control}.
We analytically compute the gradient $\nabla_{\vec t} \hspace{0.6mm} \mathcal{C}$, which significantly accelerates convergence.
In this particular scenario, the derivative with respect to $t_k$ is
\begin{equation}
\begin{aligned}
    \frac{\partial\mathcal{C}}{\partial t_k} &= -2\mathrm{Re}\{\bra{\psi}U_{\vec t}\ket{\psi_0}^*\bra{\psi}\partial _{t_k}U_{\vec t}\ket{\psi_0}\}\\
    &=-2\mathrm{Re}\{\bra{\psi}U_{\vec t}\ket{\psi_0}^*\bra{\psi}U_K\ldots\partial _{t_k}U_{k}\ldots U_2U_1\ket{\psi_0}\}.
\end{aligned}
\end{equation}
For this particular case, the derivative term is very easy to calculate,
\begin{equation}
    \partial _{t_k}U_{k} =\partial _{t_k}e^{-iH_{z,x}t_k} = -iH_{z,x}U_k.
\end{equation}

To implement a target unitary transformation $U$ in the set SU(10), the cost function is defined as
\begin{align}
    \mathcal{C}=-|\mathrm{tr}[U^\dagger U_{\vec{t}}]|^2/d^2,
\end{align}
and the derivative of this cost function with respect to $t_k$ is
\begin{align}
    \begin{aligned}
    \frac{\partial\mathcal{C}}{\partial t_k} &= -2 \mathrm{Re}\{\mathrm{tr}[U^\dagger U_{\vec{t}}]^*\,\mathrm{tr}[U^\dagger \partial_{t_k}U_{\vec{t}}]\,\}/d^2.
\end{aligned}
\end{align}
We compute this gradient and supply it to a numerical optimizer, targeting an infidelity of $1-\mathcal{F}=10^{-8}$.
We show below numerical results for both state preparation and unitary implementation using this alternating laser control protocol.

\subsection{Arbitrary State and Unitary Preparation}

\begin{figure}[!htp]
    \centering
    \includegraphics[width =1\columnwidth]{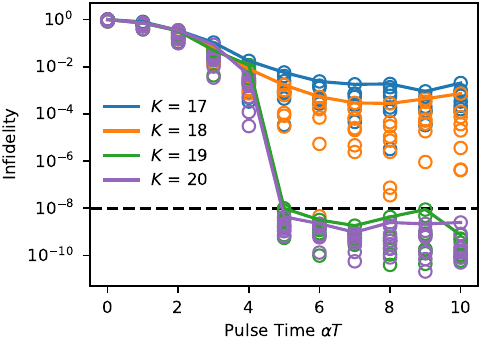}
    \caption{ Preparation of arbitrary states for different numbers of pulses in the control sequence. The $x$-axis is the pulse time $\alpha T$, in units of inverse light shift energy, $\Omega^2/4\Delta_c$, scaled by $\alpha$. The logarithmic infidelity is plotted on the y-axis. Different colors correspond to different numbers of steps, $K$. The circles correspond to 8 randomly generated states sampled from the Haar measure and the lines correspond to the slowest state, hence the worst case scenario. For $K\geq19$, the control sequence is sufficient for arbitrary state preparation with a QSL around $5<T\leq6$. We choose $1-10^{-8}$ as the target fidelity denoted by the dashed line. }
    \label{fig:state_prep_time_scan}
\end{figure}

\begin{figure}[!htp]
    \centering
    \includegraphics[width =1\columnwidth]{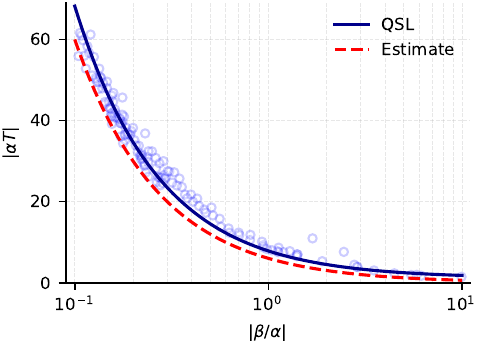}
    \caption{ Quantum Speed Limit for state preparation in dimensionless units $T$ (scaled by $1/\alpha$) as a function of $|\beta/\alpha|$. Numerical QSL values, shown as circles, are obtained by averaging the time required for state transfer from the fiducial $\ket{+9/2}$ state to 10 Haar random states for different values of detunings. The fit (solid line - QSL) is shown for $T=a/|\beta|+b/|\alpha|$, with $a=2.14\times\pi$,b=$1.12$. The analytic estimate (dashed line) $T\sim 6/|\beta|$ is obtained by numerically averaging the Wehrl entropy generation rate for maximal Wehrl entropy state preparation using Eq. (\ref{eqn:QSLestimate}), showing close agreement.
    }\label{fig:state_prep_alpha_beta}
\end{figure}
\begin{figure}[h]
    \centering
    \includegraphics[width=1\linewidth]{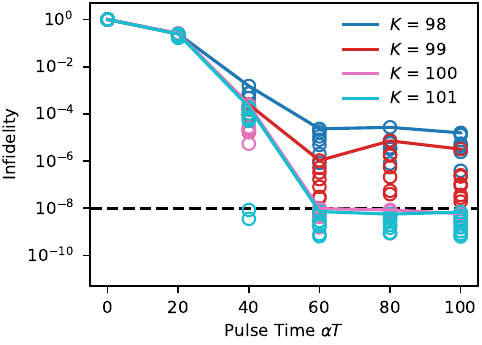}
    \caption{Preparation of arbitrary target unitary maps in SU(10) for different numbers of pulses in the control sequence.   The infidelity is found using GRAPE optimal control for 8 random unitary maps sampled from the SU(10) Haar measure. It is evident that the target fidelity is reached for at least 100 steps, as expected.}
    \label{fig:Unitary_prep_time_Scan}
\end{figure}

We first consider preparation of arbitrary states from the fiducial initial state $\ket{\psi_0}=\ket{^1S_0,\;I=9/2,m_I=9/2}$. We generate 8 Haar random states in this Hilbert space and optimize pulse sequences using GRAPE, varying the total number of steps $K$. To be able to prepare any arbitrary $d$-dimensional state, the control protocol must provide as many free parameters as the arbitrary state itself. A pure state in $d$ dimensions has $2d-2$ real parameters, which equals $18$ for $d=10$. Our protocol's parameter set $\vec{t}=\{t_1,t_2\ldots t_K\}$ contains $K$ pulses subject to one constraint $\sum_j t_j=T$, leaving $K-1$ independent parameters.
Therefore, we require
\begin{equation}
    K-1\geq2d-2,
\end{equation}
which implies $K\geq 19$ for universal state preparation in $d=10$.
This threshold is confirmed numerically in Fig.~\ref{fig:state_prep_time_scan}, where we examine the optimal fidelity obtained using GRAPE as a function of total time $T$ for a fixed arbitrary state preparation task. It is shown that sequences with $K=17,18$ steps do not reach high fidelity, whereas $K=19,20$ achieve the target fidelity after a certain minimal time, the QSL. 

{For unitary synthesis, we employ a phase-insensitive cost function, allowing the target unitary to be realized up to a global phase, corresponding to an element of SU(\(d\)). GRAPE optimization establishes control over the traceless generators of SU(\(d\)), requiring at least \(d^2-1\) independent control parameters.} 
Hence, for preparation of unitary maps in the set $SU(d)$, we require 
\begin{align}
    K-1 \geq d^2-1
\end{align}
parameters, implying $K\geq 100$ for $d=10$. This threshold for unitary preparation is confirmed in Fig. \ref{fig:Unitary_prep_time_Scan}. It is evident that the target infidelity of $10^{-8}$ is reached only for $K=100,101$ steps, but remains unreachable for 98 and 99 steps.
Thus, our parameter-counting heuristic accurately predicts the onset of universal controllability with this alternating pulse control protocol.

The curves exhibit the typical behavior seen in optimal control problems. Given a sufficient number of parameters $K$, after the minimum required time, the achievable infidelity reaches the target value. Using this near-monotonicity property, we determine the QSL for state preparation, defined as the minimum time required to implement a given state preparation under a specific Hamiltonian and control constraints. We employ a binary search algorithm to find this point~\cite{knuth2005art}.

In Fig. \ref{fig:state_prep_alpha_beta}, we plot the QSL for arbitrary state preparation scaled by $1/\alpha$ as a function of $|\beta/\alpha|$. Here, scaling up $\alpha,\beta$ results in scaling down the speed limit by the same factor. In addition the speed limit does not depend on the signs of $\alpha,\beta$. Hence, QSL as a function of $\alpha,\beta$ can be represented by scaling the speed limit by $\alpha$ as a function of the absolute value of the ratio, $|\beta/\alpha|$. In addition, we find the average Wehrl entropy generation rate of the control trajectories of maximal Wehrl entropy state preparation for random values of $\alpha, \beta$, and calculate an estimate of the QSL using Eq. (\ref{eqn:QSLestimate}). Only the tensor coefficient $\beta$ is relevant in this analysis, since the vector term does not contribute to Wehrl entropy generation. Our speed limit estimate, $T\sim 6/|\beta|$, matches very closely with the numerical data, showing that most of the time required for state preparation is utilized for Wehrl entropy generation, or spreading the Majorana stars.

\begin{figure}[!htp]
    \centering
    \includegraphics[width=1\linewidth]{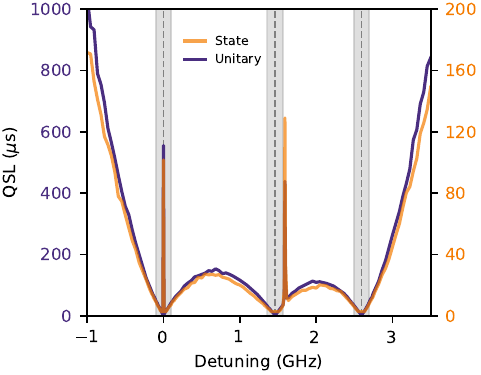}
    \caption{Quantum Speed Limit as a function of detuning for a Rabi frequency of $\Omega/2\pi = 50$ MHz. Orange corresponds to arbitrary state preparation and purple to implementation of arbitrary SU(10) unitary maps.  The shaded region corresponds to detuning for which adiabatic elimination of the excited state is not a good approximation.  We see excellent operating points detuned about halfway between the hyperfine resonances, with arbitrary state preparation on the order of a few tens of microseconds and full SU(10) maps in a time of order a few hundreds of microseconds.} 
    \label{fig:QSL}
\end{figure}

The achievable speed of the desired map will depend on the available intensity and detuning. Figure \ref{fig:QSL} shows the QSL as a function of detuning for a Rabi frequency of $\Omega/2\pi =50$ MHz, achievable with an intensity of $I =266\; \mathrm{W/cm}^2$.  At a detuning of $\Delta/2\pi= 500$ MHz from hyperfine resonance, arbitrary states can be prepared on the order of a few tens of microseconds and arbitrary SU(10) gates on the order of hundreds of microseconds.  At this intensity and detuning the saturation parameter is $s=2.5 \times 10^{-3}$.  Our model assumes linear response of the atomic polarizability; predictions of the ultimate speed limits and fidelity must be consistent with this assumption.

\subsection{Decoherence-limited fidelity}

The $^3P_1$ manifold has a  lifetime of $\tau = 21 \mu$s corresponding to linewidth of $\Gamma/2\pi = 7.5$~kHz. 
This fundamentally limits the fidelity achievable by our protocol through decoherence induced by photon scattering and the corresponding optical pumping.  To determine the effect of decoherence on the achievable fidelity, we simulate the master equation dynamics on the ground manifold. After adiabatic elimination of the $^3 P_1$ manifold, the master equation on the ground manifold is~\cite{longpaper},
\begin{align}
    \frac{d\rho}{dt}=-\frac{i}{\hbar}(H_{\mathrm{eff}} \rho - \rho H_{\mathrm{eff}}^\dagger )+ \Gamma \sum_q W_q \rho W_q^\dagger,
\end{align}
where
\begin{equation}
    H_{\mathrm{eff}} = H_{LS}-i\frac{\Gamma}{2}\sum_qW_q^\dagger W_q,
\end{equation}
is the non-Hermitian ``effective Hamiltonian" and the jump operators that define optical pumping are

\begin{equation}
\begin{aligned}
    W_q = \sum_{F'} \frac{\Omega/2}{\Delta_{F'}+i\Gamma/2}\bigg( C_{F'F}^{(0)}(\mathbf{e}_q^*\cdot \vec{\epsilon})+iC_{F'F}^{(1)}~(\mathbf{e}_q^*\times\vec{\epsilon})\cdot {\mathbf{F}}  \\
    +C_{F'F}^{(2)} ~\big(  \frac{(\mathbf{e}_q^*\cdot{\mathbf{F}})(\vec{\epsilon}\cdot{\mathbf{F}})+(\vec{\epsilon}\cdot{\mathbf{F}})(\mathbf{e}_q^*\cdot{\mathbf{F}})}{2}-(\mathbf{e}_q^*\cdot \vec{\epsilon})\mathbf{F}^2/3 \big)  \bigg).
\end{aligned}
\label{eq:Jump_ops}
\end{equation}
Here $q=0,\pm 1$ or $(\pi,\sigma_\pm)$ denotes the polarization of the scattered photon, and $C^{(K)}_{F'F}$ are the same scalar, vector, and tensor coefficients in Eq. (\ref{eq:lightshifthamiltonian}).

We simulate the generation of Haar random states by first using GRAPE and quantum optimal control to find the waveform for the ideal, unitary evolution, and then using the resulting pulse sequence to solve the full master equation, including decoherence. This gives us an upper bound on the fidelity we can achieve for a given choice of parameters.

To compute the infidelities for state preparation and unitary synthesis, we use the trace overlap and process fidelities, which are defined as, 
\begin{align}
&\mathcal{F}_{\ket{\psi}}=\bra{\psi}\rho_{\vec{t}}\ket{\psi}, \\
&\mathcal{F}_U=\mathrm{tr}[(U^*\otimes U)^\dagger \mathcal{E}_{\vec{
t
}}]/d^2 .
\end{align}
Here, $\ket{\psi}$ is the target state and $\rho_{\vec{t}}$ is the state prepared using the optimal control sequence in the presence of decoherence. Similarly, $U$ is the target unitary and $\mathcal{E}_{\vec{t}}$ is the quantum process CP-map obtained from preparing the target unitary in the presence of decoherence.

\begin{figure}[!htp]
    \centering
    \includegraphics[width=1\linewidth]{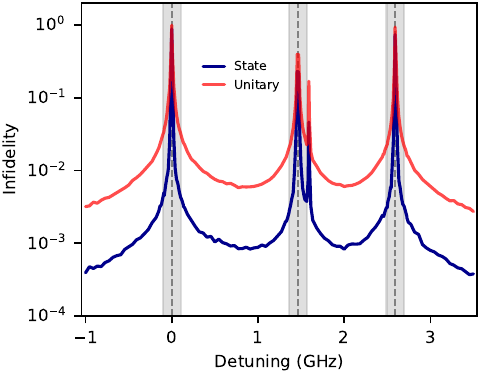}
    \caption{Decoherence-limited fidelity for optimal control of worst-case state preparation and unitary synthesis as a function of detuning. We calculate the infidelity from the full master equation based on the ideal pulse sequence, but including optical pumping. The infidelity is independent of laser intensity, under the conditions of the model. The shaded region schematically corresponds to detunings for which adiabatic elimination of the excited state is not a good approximation, here for $\Omega/2\pi=50$ MHz.} 
 \label{fig:decay_fidelity}
\end{figure}

We plot the infidelity, including decoherence, as a function of the laser detuning. We observe a number of features. The infidelity peaks when the light is tuned close to resonance with one of the hyperfine manifolds, or when $\alpha=0$.
The midpoints between the manifolds offer high fidelities. For state preparation this yields 
$\mathcal{F} > 0.999$ and for full SU(10) maps, $\mathcal{F} > 0.99$. We also note that these decoherence-limited fidelities are independent of Rabi frequency $\Omega$, as the light shifts and effective decay rate both scale as $\Omega^2$. Hence, increasing the Rabi frequency will result in faster implementations with no change in the fundamentally limited fidelity as long as we are in the low saturation regime. For $\Omega/2\pi =50$ MHz, in Fig. \ref{fig:decay_fidelity} we shade out the region near resonance in the vicinity of where the low saturation assumption breaks down.

 We see additional features as one detunes far from resonance. For detunings large compared to the hyperfine splitting, both the vector and tensor light shifts go to zero, as the $J=0$ ground state has only intrinsic scalar polarizability; the vector and tensor polarizability arise from the hyperfine coupling. Importantly, we must consider the scaling of the residual light shift compared to the rate of decoherence.  As $\sum_{F'} C^{(1)}_{FF'}=\sum_{F'} C^{(2)}_{FF'} =0$, taking $\Delta_{FF'}=\Delta +\delta_{F'}$ in the far detuned limit, the vector and tensor coefficients can be approximated as
\begin{eqnarray}\label{eq:alphabeta}
    \alpha &\approx& \sum_{F'}\frac{\Delta_c}{\Delta +\delta_{F'}}C^{(1)}_{FF'} \approx -\frac{ \Delta_c \tilde{C}^{(1)}}{\Delta^2} \\
    \beta &\approx& \sum_{F'}\frac{\Delta_c}{\Delta +\delta_{F'}}C^{(2)}_{FF'} \approx -\frac{ \Delta_c \tilde{C}^{(2)}}{\Delta^2}, 
\end{eqnarray}
where $\tilde{C}^{(K)} = \sum_{F'} \delta_{F'} C^{(K)}_{F F'}$. 


{Whether far detuning is advantageous depends on how optical pumping scales relative to the lightshifts, and here there is a qualitative difference between alkali and alkaline-earth atoms.
In alkali atoms in their ground state, for detunings that are large compared to the excited state hyperfine splitting but small compared to the fine structure, the rate of optical pumping due to spin-changing Raman scattering falls off as $1/\Delta^2$.  This is because the ground state is $J=1/2$, and through the fine-structure spin-orbit coupling, the jump operators have a vector component.  Since the tensor light shift also falls off as $1/\Delta^2$ at these detunings, there is no advantage to be gained by detuning further for full control~\cite{longpaper}.

In contrast, as alkaline-earth atoms have $J=0$ ground states, there is no contribution to the polarizability from spin-orbit coupling.  Both the vector and tensor polarizability fall equally fast for detunings large compared to the hyperfine splitting $|\Delta|\gg\delta_{F'}$.  In this regime, all spin-changing optical pumping transitions fall as $1/\Delta^4$ (see Eq. (\ref{eq:Csums})), while  the vector/tensor light shifts scale as $1/\Delta^2$ (see Eq. (\ref{eq:alphabeta})) giving an advantage for full controllability.
Note that there is still spin-preserving the Rayleigh scattering that falls as $1/\Delta^2$ but this does not decohere the nuclear spin~\cite{omanakuttan_2024_QND}. 
Thus, by detuning far from the hyperfine states in the $^3$P$_1$ manifold, we can suppress the scattering-induced infidelity as $1/\Delta^2$, at the cost of gate times (or laser intensity) that grow as $\Delta^2$. This regime would be relevant at large laser powers when the Rabi frequency is comparable to the hyperfine splitting, $\Omega\sim\delta_{F'}$. In that case, if we operate between the hyperfine resonances, the light shifts from the individual $F'$ manifolds no longer add perturbatively.  This scaling advantage appears in alkali atoms only for detunings well beyond the THz-scale fine-structure splitting.}

\section{Summary and Outlook}
We have studied a protocol to implement arbitrary SU(10) unitary maps on the 10-dimensional Hilbert space associated with $I=9/2$ nuclear spin in the ground state of $^{87}$Sr atoms based on quantum optimal control with only optical fields.  The combined vector and tensor light shift associated with circularly polarized light tuned near the $(5s^2)\; ^1S_0 \rightarrow (5s5p)\; ^3P_1$ transition makes the system controllable.  Through an alternating sequence of pulses propagating in two orthogonal directions, the desired unitary maps are specified by the series of pulse areas.  We find these series numerically using the GRAPE algorithm both for the preparation of arbitrary states and for arbitrary full SU(10) maps.  We numerically study the quantum speed limit, given the strength of the light shift. For state preparation, we compare this to an analytic estimate based on the complexity of creating arbitrary states quantified by the phase space Wehrl entropy and Majorana stellar representation, with good agreement.

We also studied how the fidelity is limited by decoherence due to optical pumping induced by the photon scattering.  We find excellent operating points detuned near the midpoints between the hyperfine resonances in $^3P_1$; for a Rabi frequency of 50 MHz, we predict an infidelity of order $10^{-3}$ for arbitrary state preparation and of order $10^{-2}$ for Haar random SU(10) maps, with speed limits of order 10 microseconds and 100 microseconds, respectively.

Our method enables all-optical control of nuclear spin qudits in alkaline earth-like atoms. As opposed to previous methods which use phase modulated rf magnetic fields~\cite{Omanakuttan_Deutsch_10_level_Sr_PRAletters_2021}, this enables faster gate speeds and the ability to individually address the atoms. Previous methods based on optical addressing have depended on transitions between two levels at a time, equivalent to Givens rotations~\cite{Ahmed_Sr_paris_qudit_2025}. 
They correspond to the regime where $\beta\gg\alpha$, with a QSL that scales as $1/\alpha$. Compared to these methods, the protocol studied here uses the induced non-linearity efficiently and hence enables faster gates and better decay induced infidelities. 

An important next step is two-qudit entanglement.  Previous work studied a method for achieving this with Rydberg dressing~\cite{Siva_Qudit_entangler_2023}.  Further studies may show faster, more robust control schemes. These tools together provide a path towards universal quantum computation with base-$d$ qudits or encoding qubits in qudits for resource efficient fault-tolerant quantum error correction.

\begin{acknowledgments}
\textit{Acknowledgments} ---
We acknowledge useful discussions with S. Omanakuttan.  This research is supported in part by the NSF through the Q-SEnSE Quantum Leap Challenge Institute, Awards PHY-2016244, PHY-2552714 and by the Laboratory Directed Research and Development program of Los Alamos National Laboratory under project 20240295ER.  We would also like to thank the UNM Center for Advanced Research Computing, supported in part by the National Science Foundation, for providing the high performance computing resources used in this work.
{ \textbf{Note added:} While completing this manuscript, we became aware of a related and complementary work on qudits in trapped atomic ions, “Universal Quantum Control of High-Dimensional Atomic Spins via Stimulated Raman Transitions,” arXiv:2611.36772 (2026). }
\end{acknowledgments}

\appendix
\section{Local Operator Controllability}
To establish local operator controllability, we have to compute the rank of the matrix in Eq. (\ref{locmatrix}), which determines the number of independent local controls we have. We compute this utilizing spherical tensors,  

\begin{align*}
    T^k_q(J)=\sqrt{\frac{2k+1}{2J+1}}\sum_{mm'}C^{Jm'}_{Jmkq}\ket{Jm'}\bra{Jm}, \end{align*} 

which form an operator basis. 
Two relevant properties of spherical tensors are their orthonormality and commutation property~\cite{varshalovich1988quantum},
\begin{align*}
\mathrm{Tr}\{T^k_q(J)^\dagger T^{k'}_{q'}(J)\}=\delta_{kk'} \delta_{qq'},
\end{align*}

\begin{align*}
    [T^{k_1}_{q_1}(J),T^{k_2}_{q_2}(J)]=\sum_{k_3,q_3}c(k_1,q_1,k_2,q_2,k_3,q_3)T^{k_3}_{q_3}(J).
\end{align*}
where
\begin{align*}
   &c(k_1,q_1,k_2,q_2,k_3,q_3)= \sqrt{(2k_1+1)(2k_2+1)}\\&(-1)^{2J+k_3}[1-(-1)^{k_1+k_2+k_3}]\{\begin{matrix}
        k_1&k_2&k_3\\J&J&J
    \end{matrix}\}C^{k_3q_3}_{k_1q_1k_2q_2}
\end{align*}
Here, $C^{k_3q_3}_{k_1q_1k_2q_2}$ denotes the Clebsch-Gordan coefficients, and $\{\begin{matrix}
        k_1&k_2&k_3\\J&J&J
    \end{matrix}\}$ denotes the Wigner 6j  symbol. 
For our case, $J=9/2$. 

For convenience, we vectorize operators using the spherical tensor basis.
\begin{align}
    A=\sum_{k,q} c^k_q T^k_q \implies \ket{A}\rangle=\sum_{k,q} c^k_q \ket{T^k_q}\rangle 
\end{align}
This also allows us to express commutators and unitary conjugation of operators as matrices acting on the vectorized operators using the adjoint representation,
\begin{align}
    [A,B]&\implies \mathrm{ad}(A)\ket{B}\rangle ,\\ e^ABe^{-A} &\implies e^{\mathrm{ad}(A)}\ket{B}\rangle=\mathrm{Ad}(e^A)\ket{B}\rangle .
\end{align}
Here, the $\mathrm{ad}(A)$ is effectively a linear operation on the vector space with spherical tensor basis, and can be represented by a matrix. Since the adjoint operation is linear, and we can decompose any operator in the spherical tensor basis, it can be easily computed.
\begin{align}
    \mathrm{ad}(A)\ket{...}\rangle\equiv[A,...]=[\sum_{k,q}c^k_q T^k_q,...]=\sum_{k,q}c^k_q\mathrm{ad}(T^k_q)\ket{...}\rangle
\end{align}
We substitute  the basis vectors $T^k_q$ in the superkets, and obtain how the linear operation $\mathrm{ad}(A)$ transforms each basis, i.e., a matrix representation of $\mathrm{ad}(A)$. Hence, we can also compute $\mathrm{Ad}(e^A)$ by exponentiating the matrix.

Equipped with this machinery, we can compute the operators $ \partial  U_{\vec{t}}/\partial t_{j}$ as vectors in the spherical tensor representation:
\begin{equation}
\begin{aligned}
    \partial  U_{\vec{t}}/\partial t_{2k-1}
    &=-i U_{\vec{t}} \,\Pi_{j=1}^{k-1} \mathrm{Ad}(e^{it_{2j-1 }H_x}) \mathrm{Ad}(e^{it_{2j}H_z}) \ket{H_x}\rangle\\
    \partial  U_{\vec{t}}/\partial t_{2k}
    &=-i U_{\vec{t}} \,\Pi_{j=1}^k \mathrm{Ad}(e^{it_{2j-1}H_x}) \mathrm{Ad}(e^{it_{2j}H_z}) \ket{H_z}\rangle    
\end{aligned}
\end{equation}
We explicitly calculate some of the derivatives for clarity,
\begin{align*}
    \partial  U_{\vec{t}}/\partial t_{1}&=-i U_{\vec{t}} \ket{H_x}\rangle\\
    \partial  U_{\vec{t}}/\partial t_{2}&=-i U_{\vec{t}}\, \mathrm{Ad}(e^{it_{1}H_x})\mathrm{Ad}(e^{it_{2}H_z})\ket{H_z}\rangle\\
    \partial  U_{\vec{t}}/\partial t_{3}&=-i U_{\vec{t}} \, \mathrm{Ad}(e^{it_{1}H_x})\mathrm{Ad}(e^{it_{2}H_z})\ket{H_x}\rangle
\end{align*}
With these vector representations, the rank of the matrix in Eq. (\ref{locmatrix}) can be easily computed.

\section{Decoherence Scaling with Detuning}

We seek expressions for the jump operators, $W_q$, Eq. (\ref{eq:Jump_ops}), in the limit of detuning large compared to the hyperfine splitting of the $^3P_1$ state.  In that limit the irreducible vector and tensor atomic polarizability go to zero; only the irreducible scalar term survives. The former contributes to optical pumping while the latter contributes to Rayleigh scattering.  Optical pumping will lead to decoherence of the atomic coherence.  Rayleigh scattering, when it carries no ``which way information" about the internal degrees of freedom, will not cause spin decoherence.  While this will lead to atomic heating, the number of scattered photons will be small on the time scale of light-shift control.

To better understand the scaling, we write the detuning 
$\Delta_{FF'}=\Delta + \delta_{F'}$, where $\delta_{F'}$ is the excited state hyperfine splitting.  In the far detuned limit, $(\Delta + \delta_{F'})^{-1}\approx 1/\Delta-\delta_{F'}/\Delta^2$. Now, with
\begin{align}
    &\sum_{F'}C^{(0)}_{F'F}=1,\quad  \sum_{F'}C^{(1)}_{F'F}= \sum_{F'}C^{(2)}_{F'F}=0\\
    &\sum_{F'}\delta_{F'}C^{(K)}_{F'F}=\tilde{C}^{(K)},
\end{align}
to lowest order, the jump operators can be approximated as

\begin{equation}
\begin{aligned}
W_q\approx &\frac{\Omega}{2\Delta}\,\bigg( \boldsymbol{e_q^*\cdot \vec{\epsilon}_L}- i \frac{\tilde{C}^{(1)}}{\Delta} (\boldsymbol{e_q^*\times \vec{\epsilon}_L})\cdot \boldsymbol{F} \\
&- \frac{\tilde{C}^{(2)}}{\Delta}\left[ \frac{1}{2}\{(\boldsymbol{e_q^*\cdot F}),(\boldsymbol{\epsilon_L\cdot F})\} -\frac{1}{3} (\boldsymbol{e_q^*\cdot \vec{\epsilon}_L}) \,\boldsymbol{F}^2\right]\bigg), 
\end{aligned}\label{eq:Csums}
\end{equation}
where we can neglect $\Gamma/\Delta$ in this limit. 

For our protocol, we take the laser pulse to be circularly polarized.  Without loss of generality, we consider the $z$-propagating field, so  $\boldsymbol{\vec{\epsilon}_L}=e_+ $.  Then,

\begin{equation}
W_0=-\frac{\Omega}{2\Delta^2}\left( \tilde{C}^{(1)} F_+ + \tilde{C}^{(2)} \frac{1}{2}\{F_z,F_+\} \right),
\end{equation}

\begin{equation}
W_-=-\frac{\Omega}{2\Delta^2}\tilde{C}^{(2)}F_+^2,
\end{equation}

\begin{equation}
W_+=\frac{\Omega}{2\Delta} I+ \frac{\Omega}{2\Delta^2}\bigg(\tilde{C}^{(1)} F_z - \tilde{C}^{(2)}\left[ \frac{1}{2}{\{F_-,F_+\}}-\frac{1}{3} \boldsymbol{F}^2 \right]\bigg).
\end{equation}
The jump operators $W_0, W_- \sim \mathcal{O}(1/\Delta^2)$, describing the absorption of a $\sigma_+$ photon and emission of a $\pi$,$\sigma_-$ photon, respectively, correspond to optical pumping.  The rate of decoherence for these processes, generated by $W^\dag_q W_q$, thus scales as $1/\Delta^4$, falling off much more rapidly than the coherent vector/tensor light shift in this limit, which scales as $1/\Delta^2$.

In contrast, $W_+$, describing absorption and emission of $\sigma_+$ polarized photons, corresponds to Rayleigh scattering.  To the degree that the photon carries no information as to which magnetic sublevel scattered the photon, this will not lead to further nuclear spin decoherence.  We see this in the identity contribution to the jump operator, scaling as $1/\Delta$, giving a Rayleigh scattering rate  $~1/\Delta^2$.  The remaining terms in $W_+$ lead to decoherence -- they correspond to the $m$-dependent rate of Rayleigh scattering.  But these also scale as $1/\Delta^4$.  To see this, after substituting $W_+ =\Omega/(2\Delta) I +\Omega/2\Delta^2 f(\mathbf{F})$ into the master equation, we obtain,
\begin{equation}
\begin{aligned}
    &W_+ \rho W_+^\dagger -\frac{1}{2}   W_+^\dagger W_+ \rho -\frac{1}{2} \rho  W_+^\dagger W_+\\
    &=\frac{\Omega^2}{4\Delta^4}\left[f(\mathbf{F})\rho f(\mathbf{F})-\frac{1}{2}\rho f(\mathbf{F})^2-\frac{1}{2} f(\mathbf{F})^2\rho\right].
\end{aligned}
\end{equation}
The $\mathcal{O}(1/\Delta^2)$ and $\mathcal{O}(1/\Delta^3)$ terms vanish, since $f(\mathbf{F})$ is Hermitian. Hence, the decoherence terms in the master equation have a leading-order contribution of order $\mathcal{O}(1/\Delta^4)$, whereas the coherent evolution term scales as $\mathcal{O}(1/\Delta^2)$.

\bibliography{master}
\end{document}